\documentclass[aps,superscriptaddress,
nofootinbib,
prd,notitlepage,twocolumn,showkeys]{revtex4-1} 

\pdfoutput=1

\usepackage{amsfonts}
\usepackage{amsmath}
\usepackage{amssymb}
\usepackage{graphicx,color}

\usepackage{float}
\usepackage{hyperref}
\usepackage{subfigure}
\usepackage{dcolumn} % Align table columns on decimal point
\usepackage{soul}
\usepackage{ulem}
\usepackage{verbatim}
\begin{document}

%---------------------------------------------------------------------%
\title{Nearly Power-law Inflation:\\Reviving Power-law Inflation elegantly}
%---------------------------------------------------------------------%

\author{Suratna Das}
\email{suratna.das@ashoka.edu.in}
\affiliation{Department of Physics, Ashoka University,
   Rajiv Gandhi Education City, Rai, Sonipat: 131029, Haryana, India}

\author{Debadyuiti Ghosh}
\email{debadyuiti.ghosh$_$phd23@ashoka.edu.in  }
\affiliation{Department of Physics, Ashoka University,
   Rajiv Gandhi Education City, Rai, Sonipat: 131029, Haryana, India}

\author{Sanil Unnikrishnan}
\email{u.sanil@ststephens.edu }
\affiliation{Department of Physics, St. Stephen’s College, University of Delhi, Delhi 110007, India}

%%%%%%%%%%%%%%%%%%%%%%%%%%%%%%%%%%%%%%%%%%%%
\begin{abstract}

Power-law inflation, an alternative to de Sitter inflation, has always been kept away from the limelight primarily because of its inherent graceful exit problem. Though a pure de Sitter evolution has the same drawback, it has been streamlined by adapting to a quasi-de Sitter evolution. In the same spirit, we propose {\it Nearly Power-law Inflation}, where a time-dependent (decreasing) power-law exponent gradually slows down the accelerated expansion that eventually leads to graceful exit naturally. Such a time-dependent power-law exponent results from an ansatz that we propose on the first Hubble slow-roll parameter. One of the attractive features of Power-law Inflation is that its background quantities are exactly solvable analytically (unlike the case for quasi-de Sitter inflation where the analytical results are slow-roll approximated). Nearly Power-law Inflation, too, retains the same feature. The vanilla {\it Nearly Power-law Inflation}, just like Power-law inflation, yields too large tensor-to-scalar ratio to be in tune with observations. However, it can be made compatible with present data by going beyond the canonical inflaton dynamics (e.g., non-minimal coupling, or non-canonical kinetic terms, or even dissipation of the inflaton field) without hampering the exact solvability feature of {\it Nearly Power-law Inflation}. Such modifications to the inflaton dynamics are routinely done in standard quasi-de Sitter inflation to bring down large tensor-to-scalar ratios. 

%\keywords{Inflation; Power law Inflation; }
\end{abstract}
%%%%%%%%%%%%%%%%%%%%%%%%%%%%%%%%%%%%%%%%%%%

\maketitle

%%%%%%%%%%%%%\section{Introduction}

\section{Why Nearly Power-law Inflation} 

It is now common knowledge that inclusion of a brief epoch of accelerated expansion, a.k.a. cosmic inflation, in the very early phases of the evolutionary history of our Universe, helps overcome the extreme fine-tuning issues that afflicted the hot Big Bang paradigm, and in the process seeds inhomogeneities in the Universe that are essential for structure formation at later epochs \cite{Riotto:2002yw, Baumann:2009ds}. It is a trivial exercise to check by looking at the deceleration parameter, $q=-\ddot{a}a/a^2$ (where $a(t)$ is the scale factor of a Friedmann-Robertson-Walker (FRW) metric, and the overdots are derivatives w.r.t. the cosmic time $t$), that a de Sitter scale factor ($a(t)\sim e^{H_{\inf}t}$, with $H_{\rm inf}$, the Hubble parameter during inflation, being a constant) as well as a power-law scale factor ($a(t)\sim t^{q_0}$ with a constant exponent $q_0>1$) can both drive accelerated expansion required for an inflationary phase \cite{Abbott:1984fp, Lucchin:1984yf}. In fact, the de Sitter expansion is a limiting case of the power-law expansion with $q_0\rightarrow \infty$ \cite{PhysRevD.40.3939}. Both de Sitter \cite{Starobinsky:1980te, Guth:1980zm, Linde:1983gd} as well as power-law expansions \cite{Abbott:1984fp, Lucchin:1984yf, Sahni:1988zb, PhysRevD.40.3939, PhysRevD.45.1913} were explored in literature to construct viable inflationary paradigms in the initial years. While de Sitter evolution was readily standardised and accepted by the community and became a part of the mainstream cosmic inflation vocabulary \cite{Riotto:2002yw, Baumann:2009ds}, power-law expansion has only been touched on in the literature occasionally as an aside (e.g., see \cite{Tsujikawa:2000tm, Unnikrishnan:2013vga, Alhallak:2022szt, Das:2025bws, 9h2r-r64j}). 

The hurdles faced by power-law expansion as a valid inflationary background evolution are two-fold: first of all, inflationary phase fails to make a graceful exit naturally from the power-law expansion, and secondly, the standard picture of the power-law expansion for inflation, a.k.a. Power-law Inflation (PLI) \cite{Abbott:1984fp, Lucchin:1984yf}, is incompatible with the CMB observations \cite{Planck:2013jfk, Planck:2018jri} for yielding large tensor-to-scalar ratio (for legitimate choices of $q_0$ values yielding viable scalar spectral index $n_s$). Interestingly enough, de Sitter evolution for an inflationary phase, too, had both these shortcomings, namely no graceful exit as well as incompatibility with CMB observations for predicting a scale-invariant Harrison-Zeldovich spectrum ($n_s=1$) for light scalar modes that is ruled out by {\it Planck} observations with a $8.4\sigma$ statistical significance \cite{Planck:2018jri}, though the fix to these shortcomings was devised in the '80s itself which was to adapt to a quasi-de Sitter evolution as per the modern terminology \cite{Liddle:1994dx}. 
 
According to our current understanding of the inflationary dynamics, the Hubble slow-roll parameter, $\epsilon_H$ (defined as $\epsilon_H\equiv -\dot H/H^2$), is required to remain much smaller than unity during an inflationary phase ($\epsilon_H\ll1$) while the dynamics must make it grow to order unity by the end of inflation to  exit inflation gracefully ($\epsilon_H\sim1$ marks the end of an accelerated phase). It is evident that for de Sitter evolution that yields $\epsilon_H=0$ throughout (for $H_{\rm inf}$ being a constant), there's no natural graceful exit from an inflationary phase. The advantage of switching to a quasi-de Sitter evolution is that it allows the Hubble parameter, $H$, to slowly evolve (decrease) in time, yielding a non-zero and, most importantly, a time-dependent $\epsilon_H$ \cite{Liddle:1994dx} which can eventually grow to unity in order to end inflation. In its simplest realisation, such a quasi-de Sitter evolution is driven by a slowly rolling scalar field on a  `flat-enough' potential that, at some point of time, becomes steep and puts an end to the slow-rolling phase as well as inflation \cite{Liddle:1994dx, Riotto:2002yw, Baumann:2009ds}. In addition to engineering graceful exit, slow-roll dynamics also helps generate a mildly scale-dependent scalar spectrum ($n_s<1$) that was once considered to be a smoking gun test for inflationary dynamics \cite{Riotto:2002yw, Baumann:2009ds},  and now fully vetted by the observations \cite{Planck:2018jri}.  

Notably, unlike de Sitter evolution, PLI, by construction, yields $\epsilon_H\neq0$ that drives slow-roll dynamics giving rise to a nearly scale-invariant scalar spectrum. Yet, as the Hubble slow-roll parameter in PLI turns out to be a constant ($\epsilon_H=1/q_0$), the dynamics remains incapable of making a graceful exit naturally. Therefore, in the same spirit as the adaptation to quasi-de Sitter evolution, one needs to adapt to a minimal departure from PLI in order to build in a natural mechanism for graceful exit. It is evident that the obstacle to graceful exit in PLI is $\epsilon_H$ turning out to be a constant, and as $\epsilon_H$ depends only on $q_0$, the solution lies in constructing a time-dependent power-law exponent. A slowly decreasing $q_0$ with time will result in an increasing $\epsilon_H$ over time that can then eventually become $\mathcal{O}(1)$ ending inflation, and thus, alleviating the graceful exit problem of standard PLI. We dub this minimal departure from the standard PLI picture {\it Nearly Power-law Inflation} (NPLI). 

%%%%%%%%%%%%%%%%%%%%%%%%%%%%%%%%%%%%%%%%%%%%%%%%%%%%

\section{ Setting up Nearly Power-law Inflation} 

The standard PLI has a couple of attractive features: (i) the background is exactly solvable without any slow-roll approximations, and (ii) the dynamics fixes the form of the inflaton potential, unlike in the case of quasi-de Sitter evolution where any `nearly-flat' scalar potentials can do the job. It is thus desirable that the minimally extended NPLI, too, will retain these features of standard PLI in its construction. 

\begin{figure}[h!]
\centering
\includegraphics[width=0.4\textwidth]{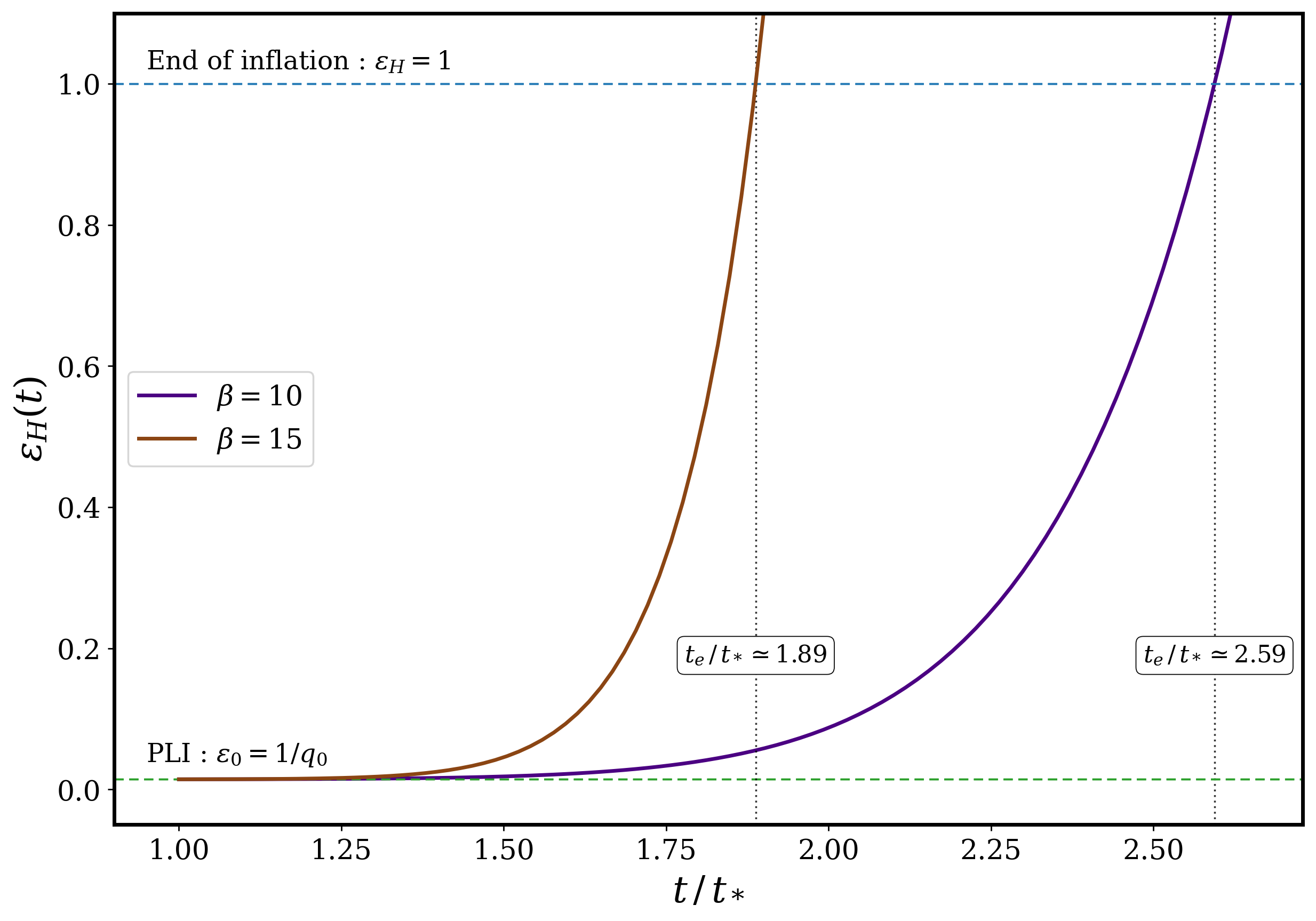}
\caption{Behaviour of the proposed ansatz of $\epsilon_H$ ($q_0=70$, $\mu=0.005$)}
\label{epsH-plot}
\end{figure}

Rather than guessing the nature of time-dependency of $q_0$, that is an essential feature of NPLI, it is easier to conjecture the nature of time-dependency of $\epsilon_H$ as one knows its desired behaviour: to remain smaller than unity during an inflationary phase, and then eventually grow to unity to terminate the accelerating phase. Therefore, we make an ansatz of the form of $\epsilon_H$ as follows: 
\begin{eqnarray}
\epsilon_H(t)=\epsilon_0\left[1+\mu\left(\frac{t}{t_*}\right)^\beta\right],
\label{ansatz}
\end{eqnarray}
where $\mu$, a positive perturbative constant that signifies the departure from standard PLI, $\beta$, another positive constant, determines the rapidity with which $\epsilon_H$ grows to unity by the end of inflation, and $t_*$ is some initial time (NPLI dynamics will be determined for $t>t_*$). However, it must be emphasized that $t_*$ doesn't signify an initial time when a PLI evolution switches to a NPLI evolution. The dynamics, as per this ansatz, is distinct from that  of PLI all along ($t>0$) as long as $\mu\neq 0$. We will show that such a form of $\epsilon_H$ will result in a slowly decreasing power-law exponent, $q_{\rm eff}(t)$. One can determine the graceful exit time $t_e \,(>t_*)$ by setting $\epsilon_H(t_e)=1$ that yields $t_e=t_*((q_0-1)/\mu)^{1/\beta}$ (denoting $\epsilon_0=1/q_0$) \footnote{It may seem from our ansatz (Eq.~(\ref{ansatz})) that $\epsilon_H$ grows unboundedly as $t\rightarrow\infty$. However, it must be kept in mind that post graceful exit, the Universe enters a decelerating phase where this ansatz is no longer valid. Thus the ansatz is valid only until graceful exit.}. Fig.~\ref{epsH-plot} shows the features of our ansatz: (i) $\epsilon_H$ remains close to $\epsilon_0$ initially and eventually grows to become unity required for graceful exit, and (ii) larger $\beta$ results in sharper rise of $\epsilon_H$ to unity. 

It is to note that, though initially $\mu(t/t_*)^\beta$ remains smaller than unity so that the dynamics remains close to standard PLI evolution ($\epsilon_H\approx\epsilon_0\ll1$), and thus can be treated perturbatively, it must eventually surpass unity to make $\epsilon_H\sim1$, and therefore can no longer be treated as a perturbative term beyond certain evolution. Yet, it turns out that the background dynamics as well as the form of the inflaton potential (as a function of $t$) can be determined {\it exactly analytically} in NPLI without either opting for any perturbative expansion of $\epsilon_H$ (in term of $\mu(t/t_*)^\beta$) or making any slow-roll approximations. NPLI thus retains both the features of the standard PLI discussed above. Here we quote the exact analytical forms of the background parameters of a NPLI evolution obtained from the above ansatz. 
%\begin{enumerate}

 {\it 1. Hubble parameter:} Integrating our ansatz for $\epsilon_H$, it is straightforward to obtain the Hubble parameter for NPLI evolution as \footnote{We set the integration constant to zero by imposing the fact that $H\rightarrow q_0/t$ as $\mu\rightarrow 0$ (the PLI limit). One cannot set the integration constant at $t=t_*$ as it doesn't set a demarkation between PLI and NPLI evolution.}
\begin{eqnarray}
H(x)=\frac{q_0}{t_* x\left[1+\frac{\mu}{\beta+1}x^{\beta}\right]},
\label{Hx-full}
\end{eqnarray}
where $x\equiv t/t_*$.
We note that by setting $\mu=0$, one recovers the PLI Hubble parameter $H(t)=q_0/t$. 
The initial behaviour of the Hubble parameter in NPLI, $H(x)\approx q_0/(t_* x)\left[1-\mu x^\beta/(\beta+1)\right]$ when $\mu x^\beta\ll1$, signifies that the Hubble parameter decreases with time faster than in the case of PLI, and therefore slowing down the accelerating expansion rate enough to terminate it eventually \footnote{$H$ decreases with time in PLI as well, but not fast enough to terminate inflation. NPLI results in a faster decreasing Hubble parameter that leads to graceful exit.}. %Thus the Hubble parameter has the required nature that will lead to a graceful exit. 

 {\it 2. Scale factor:} Integrating the Hubble parameter one obtains the scale factor for NPLI as 
\begin{eqnarray}
a(x)=a_*x^{q_0}\left[\frac{1+\frac{\mu}{1+\beta}}{1+\frac{\mu}{1+\beta}x^\beta}\right]^{\frac{q_0}{\beta}},
\label{ax-exact}
\end{eqnarray}
where $a_*=a(t_*)$. As expected, $\mu\rightarrow0$ yields the power-law scale factor of PLI. The initial behaviour ($\mu x^\beta\ll1$) of the scale factor allows one to write $a(x)\approx a_*x^{q_{\rm eff}(x)}$ with 
\begin{eqnarray}
q_{\rm eff}(t)=q_0\left[1-\frac{\mu}{\beta(\beta+1)}\frac{x^\beta-1}{\ln x}\right].
\end{eqnarray} 
It shows that our ansatz results in a slowly decreasing power-law exponent that we had argued to be the necessary and desired feature of NPLI. 

 {\it 3. Number of $e$-folds:} Rather than counting the number of $e$-folds starting from $t_*$, it is useful to count them backwards from $t_e$ as we will determine the observables 60 $e$-foldings before the end of inflation. The remaining number of $e$-folds before end of inflation, $N_{r}$, turns out to be:
\begin{eqnarray}
N_{r}(x)=\frac{1}{\beta\epsilon_0}\ln\left[\frac{(1-\epsilon_0)(\beta+1+\mu x^\beta)}{\mu x^\beta(1+\beta\epsilon_0)}\right].
\label{Nr-exact}
\end{eqnarray}
Inverting this expression to get $x(N_r)$, one can then write the background parameters as a function of $N_r$ rather than time $x$. Such as, the ansatz of $\epsilon_H$ can be written as a function of $e$-folds as 
\begin{eqnarray}
\epsilon_H(N_r)=\epsilon_0\left[1+\frac{(1-\epsilon_0)(\beta+1)}{\left[(1+\beta\epsilon_0)e^{\beta\epsilon_0N_r}-(1-\epsilon_0)\right]}\right],
\label{epsH-Nrem}
\end{eqnarray}
One can check that $\epsilon_H(N_r=0)=1$ indicating graceful exit. 
It is to note that $\epsilon_H$ once written in terms of $N_r$ doesn't depend on the parameter $\mu$ any longer. This is simply because, $\mu$ can be reabsorbed in redefining the initial time $t_*$ in the ansatz given in Eq.~(\ref{ansatz}), and as $\epsilon_H(N_r)$ doesn't refer to the initial time, it has no dependence on either $\mu$ or $t_*$. As the observables, both $n_s$ and $r$, will be derived from $\epsilon_H$ and its derivatives, we will see that none of the observables will have any dependence on $\mu$. Thus, though our anstaz appears to have two extra parameters, $\mu$ and $\beta$ than PLI, the observables will depend  only on $\beta$ making NPLI a two-parameter model ($q_0$ and $\beta$). 

\begin{figure*}[!t]
\includegraphics[width=0.33\linewidth]{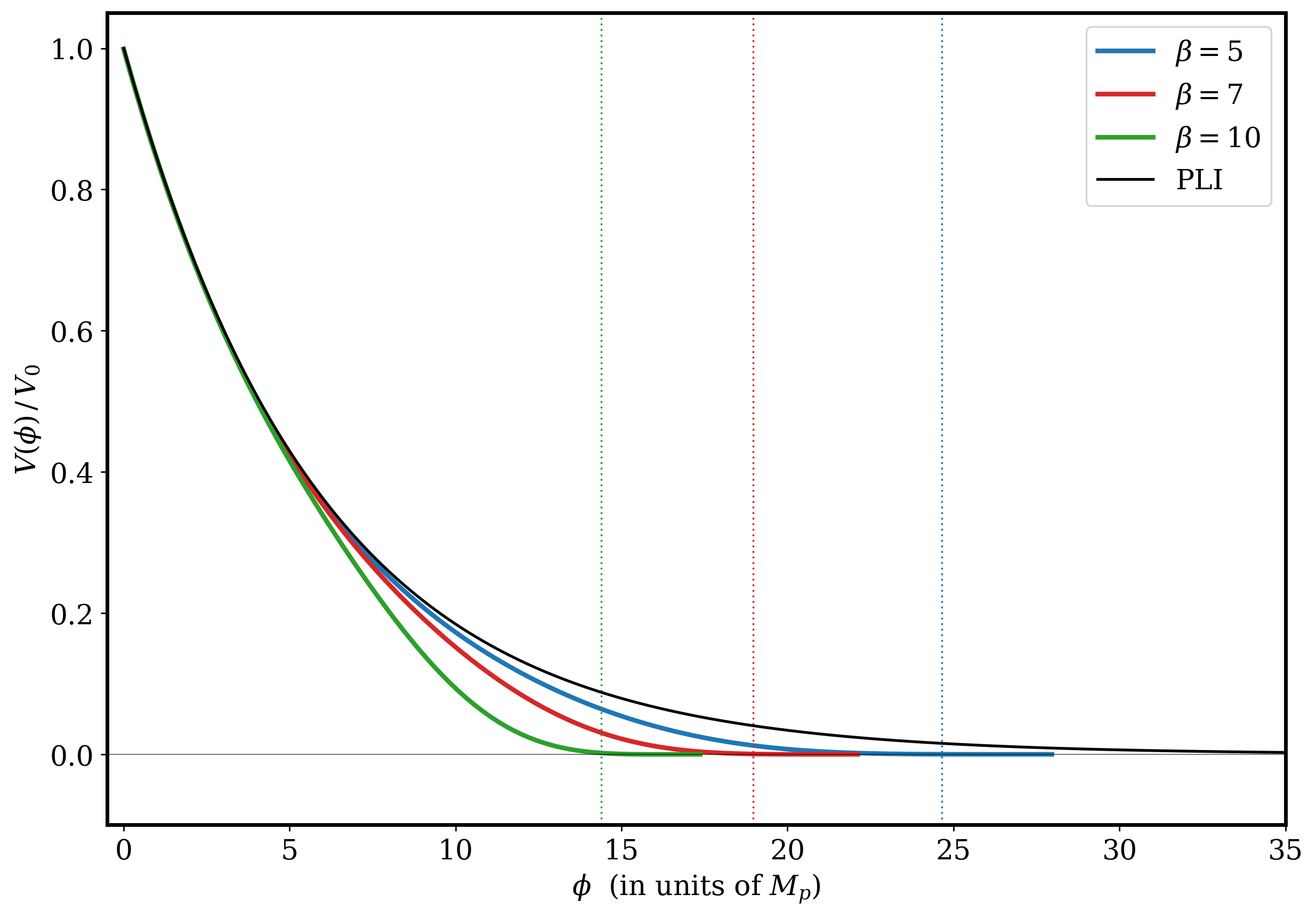}
\includegraphics[width=0.27\linewidth]{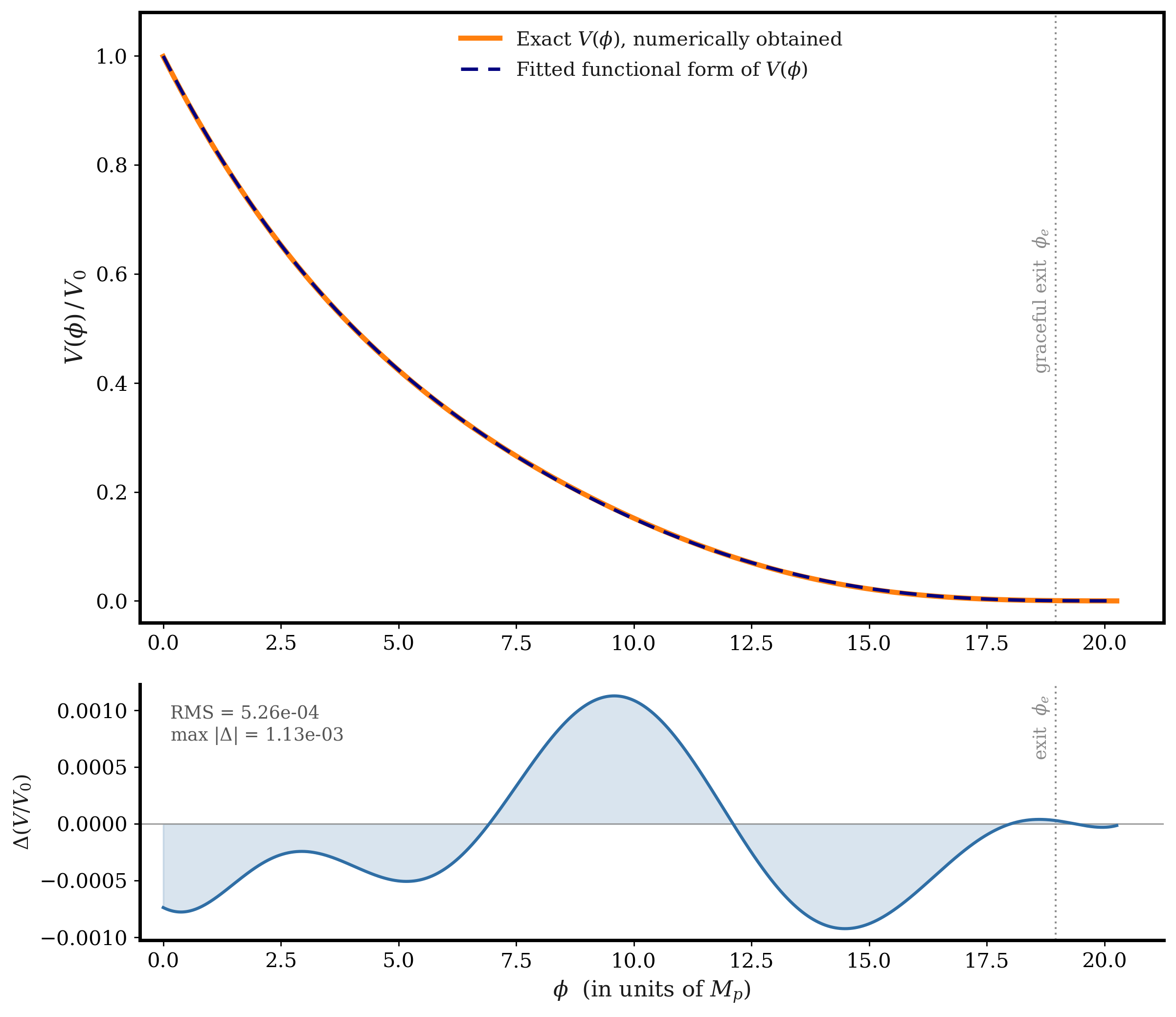}
\includegraphics[width=0.32\linewidth]{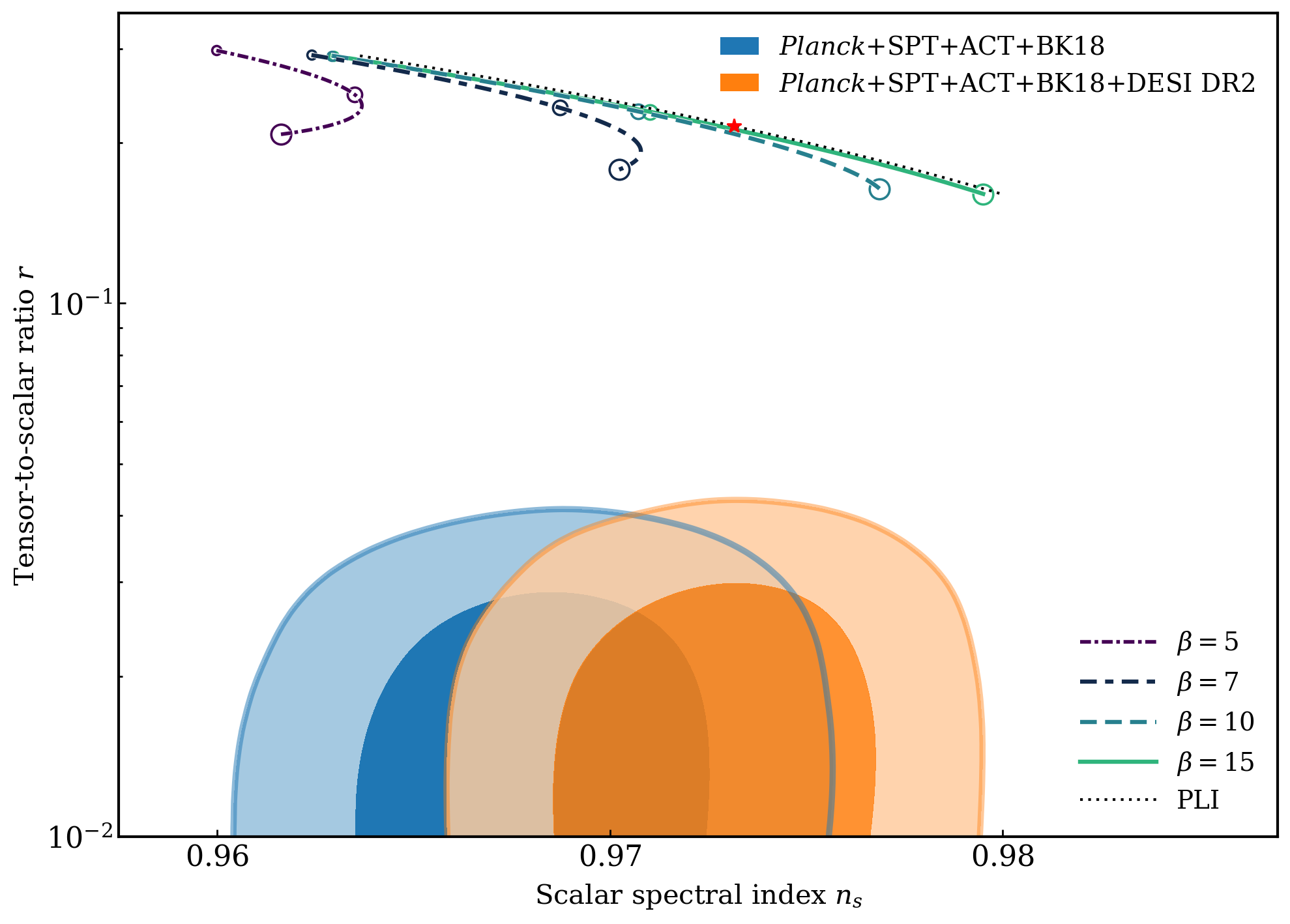}
\caption{NPLI driven by a canonical inflaton: \textbf{Left Panel}: Numerically obtained NPLI scalar potential $V(\phi)$ for different $\beta$'s (with $q_0=70$ and $\mu=0.005$) compared with the PLI potential plotted in black. The dotted vertical lines correspond to the respective graceful exit field values in NPLI. \textbf{ Middle Panel}: Numerically obtained $V(\phi)$ compared with the analytical function in Eq.~(\ref{cannonical-poly-pot}) for $n=7$ ($q_0=70$, $\mu=0.005$, and $\beta=7$). The fitted coefficients are $C_{1}=-0.002$, $C_{2}=-0.120$, $C_{3}=-1.015$, $C_{4}=10.652$, $C_{5}=-39.476$, $C_{6}=45.073$, $C_{7}=-16.101$ with $\phi_e=20.26\,M_p$. The lower panel shows the residual (difference from the numerically constructed potential) to the fit. \textbf{Right Panel}: The $n_s-r$ plot for NPLI at $N_{r}=60$, for different $\beta$'s compared to the PLI prediction (black dotted). For each $\beta$, $q_0$ is varied continuously over $q_0\in[55,100]$; hollow circles with increasing sizes mark $q_0=55, 74.5, 100$, indicating the increasing values of $q_0$ along each curve. The red star marks $q_0=74.5$, corresponding to the best-fit value of $n_s=0.9728$. The code presented in \cite{Balkenhol:2025wms} has been used to produce the $n_s-r$ contours.}
\label{NPLI-canonical}
\end{figure*}

 {\it 4. The inflaton potential:} The inflaton potential can be read from the Friedmann equations ($V=M_{p}^2H^2(3-\epsilon_H)$, here $M_{p}$ is the reduced Planck mass), that yields $V(x)$ as
\begin{eqnarray}
V(x)%&=&\frac{M_p^2q_0^2}{t_*^2}\frac{3-\epsilon_0(1+\mu x^\beta)}{x^2\left[1+\frac{\mu}{\beta+1}x^{\beta}\right]^2}\nonumber\\
= \frac{V_0}{(3-\epsilon_0)}\frac{3-\epsilon_0(1+\mu x^\beta)}{x^2\left[1+\frac{\mu}{\beta+1}x^{\beta}\right]^2},
\label{Vx-exact}
\end{eqnarray}
where $V_0\equiv M_p^2q_0^2(3-\epsilon_0)/t_*^2$.
As it is customary  (though neither necessary nor mandatory in order to obtain the observables) to express the inflaton potential as a function of the field $\phi$, it can be done by first solving for the field $\phi(x)$ from the Friedmann equations, $\dot\phi^2=2M_p^2\epsilon_HH^2$, inverting the result to obtain $x(\phi)$, and then replacing $x(\phi)$ in the above expression of $V(x)$. However, as it turns out, the solution for $\phi(x)$ for this scenario (see Eq.~(\ref{phix-exact}) in Appendix~\ref{NPLI-C})
cannot be inverted analytically to obtain $x(\phi)$. Yet, it is straightforward to obtain $V(\phi)$ numerically given the above forms of $V(x)$ and $\phi(x)$, and we display it in the left panel of Fig.~\ref{NPLI-canonical}. One can see from this figure that the numerically obtained potential initially closely follows the PLI inflaton potential $V(\phi)=V_0e^{-\sqrt{2/q_0}(\phi/M_p)}$ \cite{Lucchin:1984yf}, but deviates from this form as it nears graceful exit. We also show analytically in Appendix~\ref{NPLI-C} that the approximate NPLI potential in the initial $e$-foldings is the same as the PLI potential. 

We further show in the middle panel of Fig.~\ref{NPLI-canonical} that the numerically obtained $V(\phi)$ matches quite well with an analytical function:
\begin{eqnarray}
V(\phi)=V_0e^{-\sqrt{2/q_0}(\phi/M_p)}\left[1+\sum_{i=1}^nC_i\left(\frac{\phi}{\phi_e}\right)^i\right],
\label{cannonical-poly-pot}
\end{eqnarray}
where $\phi_e$ is the field value at graceful exit. It shows that  the departure from the PLI exponential potential in NPLI is well captured by the additional polynomial tail (for $n\geq 7$). In Appendix~\ref{NPLI-correction}, we explain what should be the lowest power of the polynomial needed to obtain the correct background dynamics (that turns out to be $n=7$). We also show that a scalar field background dynamics along this analytical form of a potential closely follows the background dynamics that emerges from our ansatz. Therefore, this fitted potential shows how the NPLI potential differs from the one in PLI as well as can  act as a guidance in unravelling a particle physics picture that may lead to NPLI dynamics. 

%%%%%%%%%%%%%%%%%FIGURE01%%%%%%%%%%%%%%%%%%%
%%%%%%%%%%%%%%%%%%%%%%%%%%%%%%%%%%%%%%%%%%%%%

%\begin{widetext}
%%%%%%%%%%%%%%%%%FIGURE02%%%%%%%%%%%%%%%%%%%
%\begin{center}
%\begin{figure}[h!]
%\subfigure[\, Numerically obtained inflaton potential $V(\phi)$ for NPLI for different values of $\beta$ (with $q_0=70$ and $\mu=0.005$) compared with the PLI potential plotted in black. The dotted vertical lines correspond to the respective graceful exit field values in NPLI.]{\includegraphics[width=7.5cm]{NPLI_C_potential.png}}
%\subfigure[\, Comparing the numerically obtained $V(\phi)$ with an analytical function given in Eq.~(\ref{cannonical-poly-pot}) for $n=7$ (with $q_0=70$, $\mu=0.005$, and $\beta=7$). The fitted coefficients are $C_{1}=-0.002$, $C_{2}=-0.120$, $C_{3}=-1.015$, $C_{4}=10.652$, $C_{5}=-39.476$, $C_{6}=45.073$, $C_{7}=-16.101$ with $\phi_e=20.26\,M_p$. The lower panel shows the residual (difference from the numerically constructed potential) to the fit.]{\includegraphics[width=7.5cm]{NPLI_C_poly_fit_degree_7.png}}
%\caption{The inflaton potential of NPLI} 
%\label{NPLI-canonical-pot}
%\end{figure}
%\end{center}
%%%%%%%%%%%%%%%%%%%%%%%%%%%%%%%%%%%%%%%%%%%%%
%\end{widetext}
%\end{enumerate}

\subsection{ Compatibility of NPLI with current  observations}

It was pointed out before that the standard PLI is not compatible with the current observations for yielding large tensor-to-scalar ratio \cite{Planck:2018jri}. As NPLI evolves like PLI during the initial $e$-folds and only deviates from PLI around the graceful exit, one can expect NPLI to be in tension with the observations as well for the very reason. In the right panel of Fig.~\ref{NPLI-canonical}, we show the $n_s-r$ plot for NPLI against the current data sets by Planck \cite{Planck:2018jri}, SPT \cite{SPT-3G:2025bzu, SPT-3G:2026krg}, ACT \cite{AtacamaCosmologyTelescope:2025blo, AtacamaCosmologyTelescope:2025nti}, BICEP \cite{BICEP:2021xfz} and DESI DR2 \cite{DESI:2024mwx, DESI:2024uvr, DESI:2025zgx}. As expected, we can see in this figure that NPLI for viable model parameters that yield the observed value of $n_s$, the NPLI scenario produces large $r$, making this vanilla NPLI scenario incompatible with observations. The analytical forms of the NPLI observables ($n_s$, $n_T$, and $r$) are presented in Appendix~\ref{observables}.

%%%%%%%%%%%%%%%%%FIGURE03%%%%%%%%%%%%%%%%%%%
%\begin{figure}[h!]
%\centering
%\includegraphics[width=0.4\textwidth]{NPLI_C_r_ns.png}
%\caption{The $n_s-r$ plot for the NPLI scenario at $N_{r}=60$, for $\beta=5,7,10,15$ compared to the PLI prediction (black dotted). For each $\beta$, $q_0$ is varied continuously over $q_0\in[55,100]$; hollow circles with increasing sizes mark $q_0=55, 74.5, 100$, indicating the increasing values of $q_0$ along each curve. The red star marks $q_0=74.5$, corresponding to the best-fit value of $n_s=0.9728$. The code presented in \cite{Balkenhol:2025wms} has been used to produce the $n_s-r$ contours.}
%\label{ns-r-NPLI}
%\end{figure} 
%%%%%%%%%%%%%%%%%%%%%%%%%%%%%%%%%%%%%%%%%%%%%

\section{Going beyond vanilla NPLI} 

Going beyond the vanilla canonical single-field slow-roll inflation to accommodate potentials that otherwise yield large tensor-to-scalar ratios is a standard practice in inflationary cosmology. For example, the simplest inflationary potential, i.e., the quartic self-interaction, is ruled out when analyzed within vanilla single-field inflation for yielding large $r$ \cite{Planck:2013jfk, Planck:2018jri}, while it becomes compatible with observations when one goes beyond the vanilla inflationary scenario. There are several ways one can go beyond the vanilla inflationary scenario, such as by introducing (i)  non-minimal coupling of the inflaton field (a.k.a. the Higgs inflation \cite{Bezrukov:2007ep}), (ii)  non-canonical kinetic terms (e.g. the $k$-inflation \cite{Armendariz-Picon:1999hyi}), (iii) dissipation of the inflaton field that maintains a subdominant thermal bath during inflation (a.k.a. Warm Inflation \cite{Berera:1995ie, Kamali:2023lzq, Berera:2023liv}) to name a few. All these modifications to the vanilla model help bringing down the tensor-to-scalar ratio for various reasons, such as (i) the large non-minimal coupling in Higgs inflation flattens the potentials in the Einstein frame suppressing the potential slow-roll parameters which then suppresses $r$ \cite{Bezrukov:2007ep}, (ii) the non-canonical kinetic term in $k$-inflation reduces the sound speed of the scalar perturbations that helps lowering $r$ \cite{Garriga:1999vw, Unnikrishnan:2012zu}, and (iii) Warm Inflation enhances the scalar power spectrum while leaving the tensor spectrum unaffected that results in lower values of $r$ \cite{Bartrum:2013fia, Berera:2025vsu}. Interestingly, all these three beyond the vanilla model modifications of standard inflation have been explored in the context of PLI as well, e.g. see (i) non-minimal coupling of scalar field in PLI \cite{Tsujikawa:2000tm}, (ii) non-canonical kinetic terms of scalar field in PLI \cite{Unnikrishnan:2013vga}, and (iii) Warm PLI \cite{Alhallak:2022szt}. However, as the background remains power-law despite different scalar dynamics, none of these modifications can address the issue of graceful exit of PLI. %As we now know how the background of PLI should be modified in order to end inflation gracefully, a.k.a. NPLI, one can explore different ways to further modify the inflaton dynamics that can help bring down the value of $r$ and make NPLI an observationally viable inflationary scenario. It is evident that irrespective of how one modifies the scalar dynamics, the background will evolve as NPLI. However, each modification to the scalar field will yield a different inflaton potential from the one we obtained for the vanilla NPLI. 

Here, we will only consider the case of non-canonical kinetic terms of inflaton to address the issue of large tensor-to-scalar ratio of NPLI, and to do so we will consider a specific Lagrangian of the inflaton field: 
\begin{eqnarray}
{\mathcal L}(X,\phi)=X(X/M^4)^{\alpha-1}-V(\phi),
%\label{Lag}
\end{eqnarray}
where $X=\dot\phi^2/2$, $\alpha$ is a number greater than unity ($\alpha=1$ corresponds to the canonical case), and $M$ is some mass scale. Such a non-canonical term results in a constant sound speed of the scalar perturbations ($c_s^2=1/(2\alpha-1)<1$). The reason behind choosing such a particular Lagrangian for a non-canonical scalar is that this Lagrangian has already been explored in the context of PLI in \cite{Unnikrishnan:2013vga}, where it was shown that the modified sound speed of the scalar perturbations  did bring down the value of $r$ and helped making PLI compatible with the Planck data. The non-canonical kinetic term resulted in an inverse power-law inflaton potential $V(\phi)\sim \phi^{-2\alpha/(\alpha-1)}$ in PLI. Graceful exit was achieved in \cite{Unnikrishnan:2013vga} by patching this inverse power-law potential with a power-law branch  ($V(\phi)\sim \phi^{2\alpha/(\alpha-1)}$) from the right end  that creates a minima of this constructed potential at the junction helping both in ending inflation as well as allowing reheating process to take place post inflation.

%%%%%%%%%%%%%%%%%FIGURE03%%%%%%%%%%%%%%%%%%%
\begin{figure*}[!t]
\includegraphics[width=0.33\linewidth]{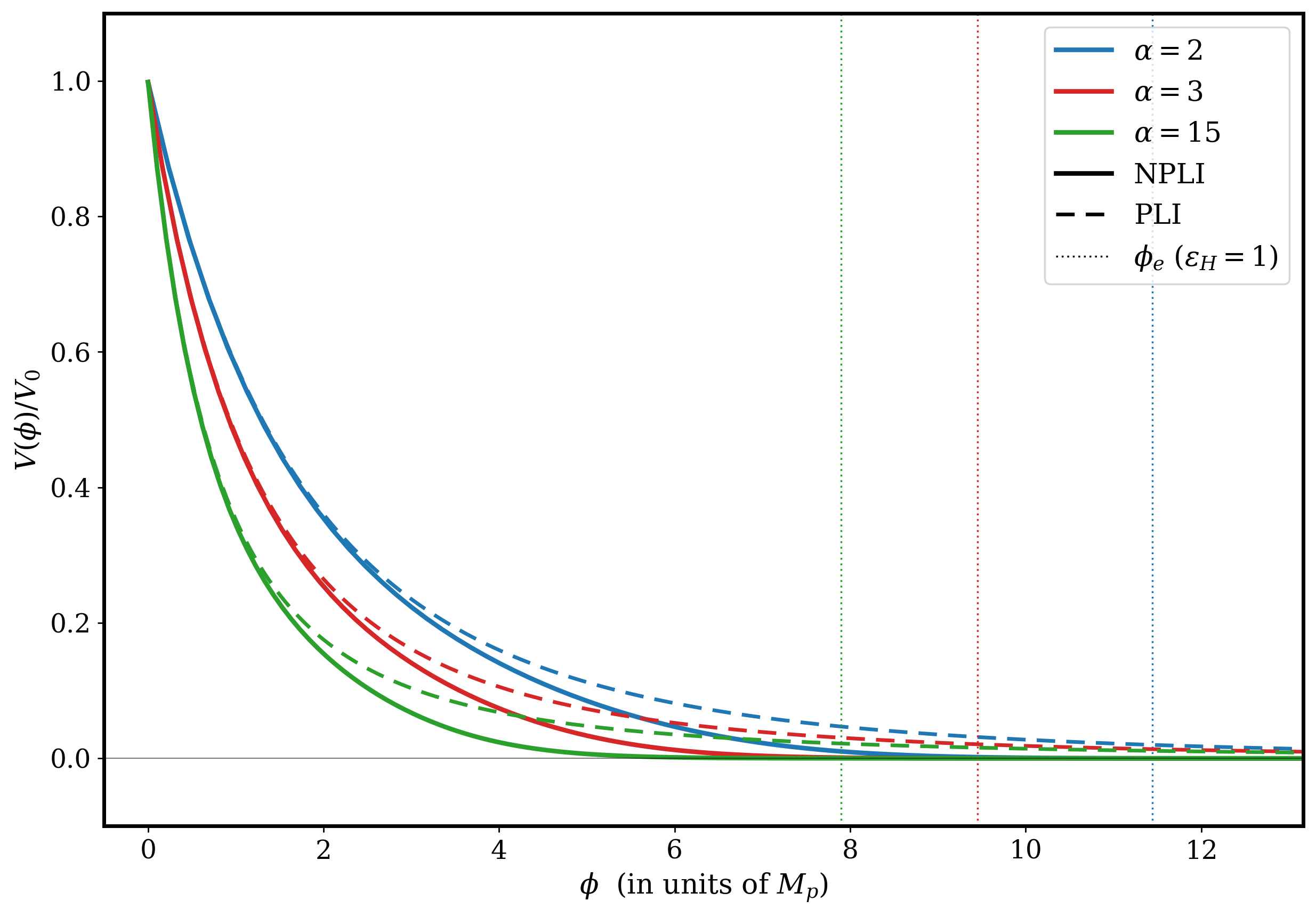}
\includegraphics[width=0.27\linewidth]{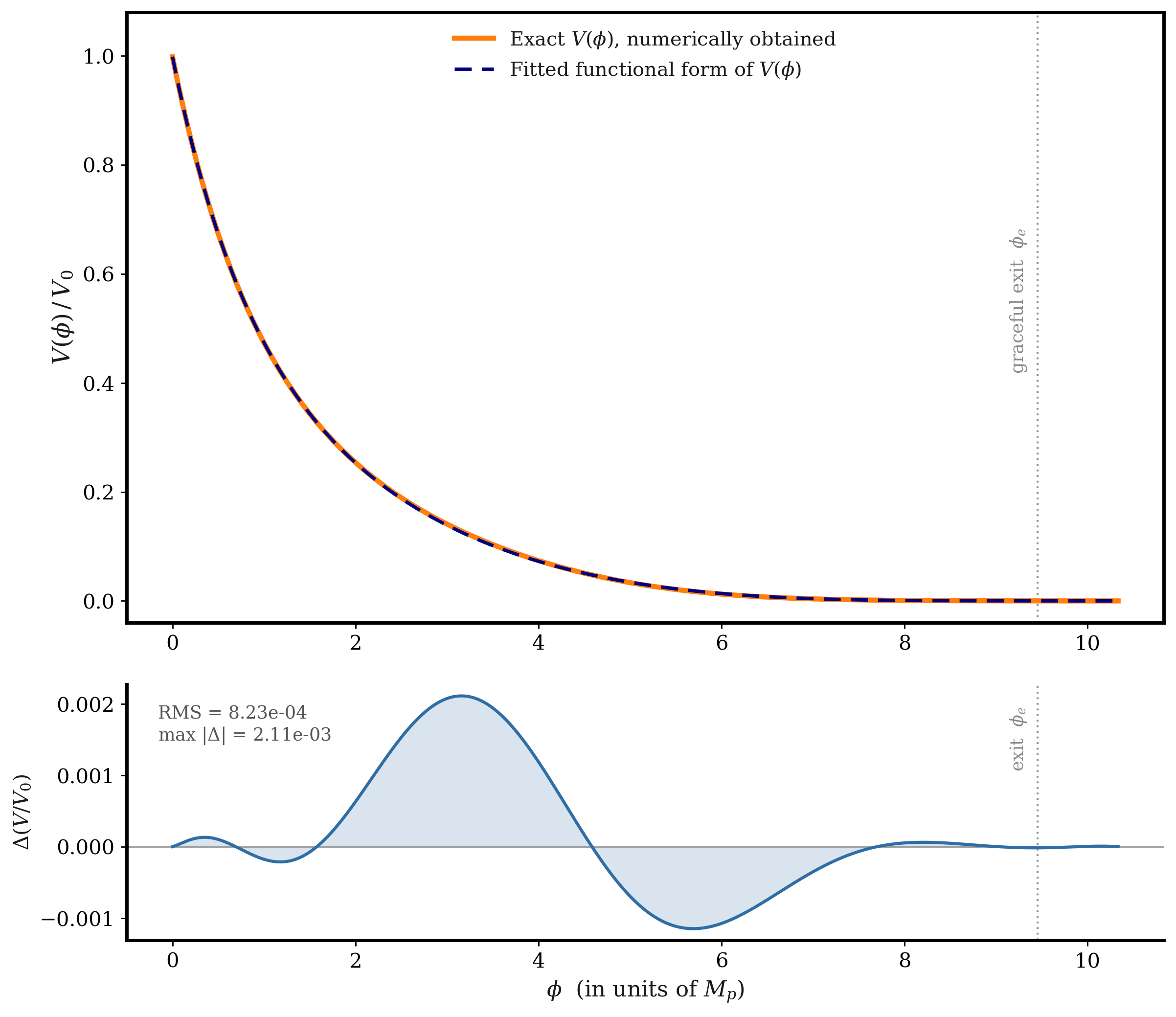}
\includegraphics[width=0.32\linewidth]{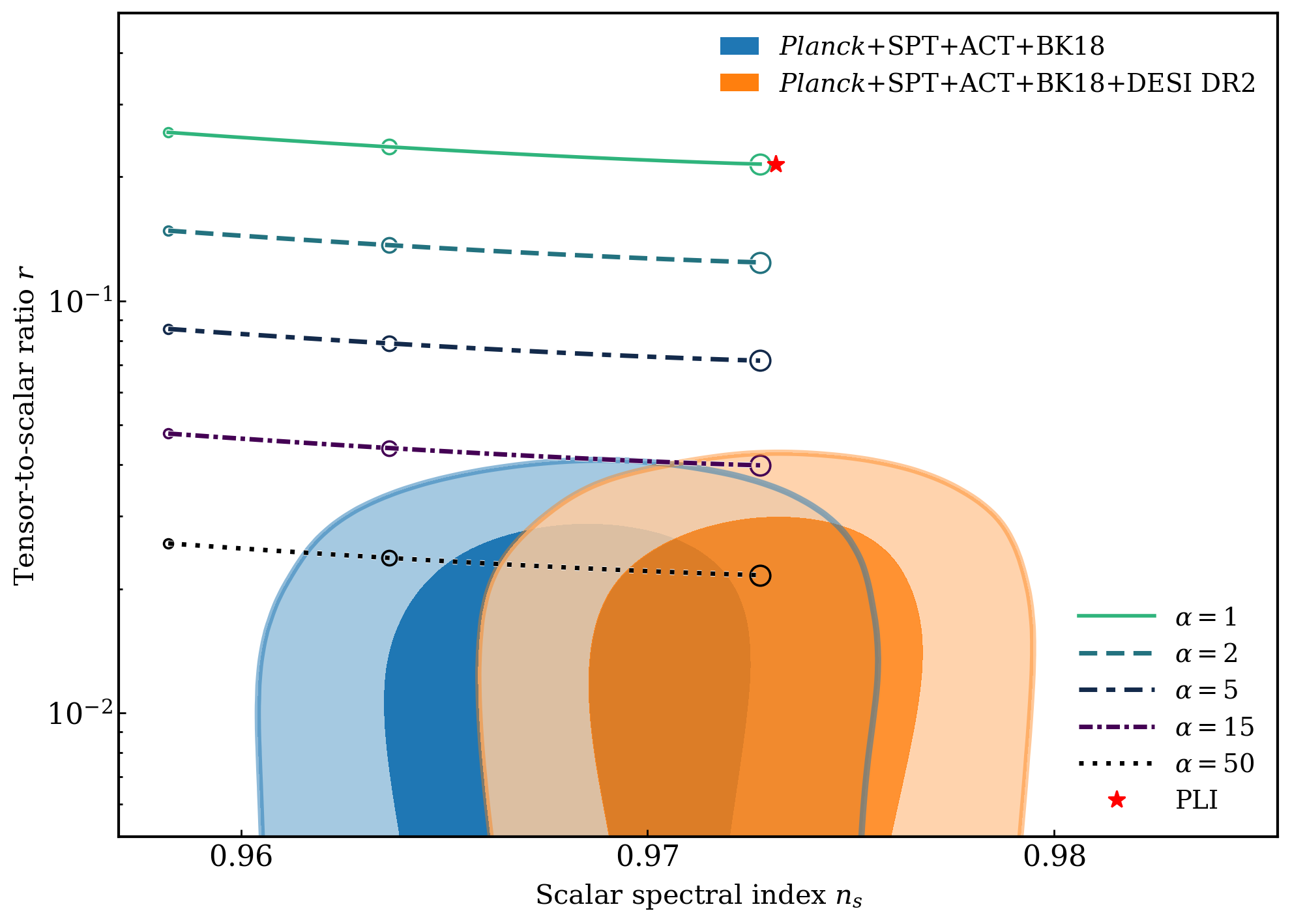}
\caption{NPLI driven by a non-canonical inflaton: \textbf{Left Panel}: Numerically obtained NPLI non-canonical scalar potential $V(\phi)$ for different $\alpha$'s (with $q_0=70$, $\mu=0.005$, and $\beta=5$) plotted in solid lines, and compared with respective PLI potentials plotted in dotted lines. The dotted vertical lines correspond to the respective graceful exit field values in NPLI. \textbf{Middle Panel}: Numerically obtained non-canonical NPLI $V(\phi)$ compared with the analytical function given in Eq.~(\ref{non-cannonical-poly-pot}) for $n=7$ (with $q_0=70$, $\mu=0.005$, $\beta=5$, and $\alpha=3$). The fitted coefficients are $C_{1}=-0.033$, $C_{2}=-0.451$, $C_{3}=4.776$, $C_{4}=-46.664$, $C_{5}=95.775$, $C_{6}=-75.125$, $C_{7}=20.725$ with $\phi_e=9.45\,M_p$. The lower panel shows the residual (difference from the numerically constructed potential) to the fit. \textbf{Right Panel:} The $n_s-r$ plot for non-canoncial NPLI at $N_{r}=60$, for different $\alpha$'s compared to the canonical NPLI prediction (solid light green). For each $\alpha$, $\beta$ is varied continuously over $\beta\in[4,15]$ ($q_0= 74.5$); hollow circles with increasing sizes mark $\beta=4, 5, 15$, indicating the increasing values of $\beta$ along each curve. The red star marks the central $n_s$ value of $0.9728$ for PLI. The code presented in \cite{Balkenhol:2025wms} has been used to produce the $n_s-r$ contours.}
\label{NPLI-non-canonical}
\end{figure*}
%%%%%%%%%%%%%%%%%%%%%%%%%%%%%%%%%%%%%%%%%%%%%

This non-canonical Lagrangian analyzed in a NPLI background will exit inflation naturally due to NPLI driven background evolution. The NPLI ansatz for $\epsilon_H$ as given in Eq.~(\ref{ansatz}), as well as all the background parameters, $H(x)$,  $a(x)$, and $N_r(x)$ as given in Eq.~(\ref{Hx-full}), Eq.~(\ref{ax-exact}) and Eq.~(\ref{Nr-exact}), respectively, will remain unaltered in the non-canonical scenario. However, as the energy density and pressure of the scalar field will now be different from the canonical case due to the non-canonical kinetic term, the Friedmann equations will result in a different form of the potential 
\begin{eqnarray}
V(x)=\frac{V_0}{3-\frac{2\alpha-1}{\alpha}\epsilon_0}\frac{3-\frac{2\alpha-1}{\alpha}\epsilon_0(1+\mu x^\beta)}{x^2\left[1+\frac{\mu}{\beta+1}x^\beta\right]^2},
\label{Vx-non-c}
\end{eqnarray}
where $V_0=M_p^2q_0^2(3-(2\alpha-1)\epsilon_0/\alpha)/t_*^2$. In this case too, it is not possible to invert $\phi(x)$ (see Appendix~\ref{NPLI-NC}) analytically to obtain $x(\phi)$, and we do not have an analytical form of $V(\phi)$. However, as in the canonical case, one can obtain $V(\phi)$ numerically given $V(x)$ and $\phi(x)$ which we display in the left panel of  Fig.~\ref{NPLI-non-canonical}. We compare the NPLI potentials $V(\phi)$ (for different values of $\alpha$) that we obtained numerically with that of their corresponding PLI forms derived in \cite{Unnikrishnan:2013vga} as 
\begin{eqnarray}
V(\phi)=\tilde{V}_0(\phi/M_p)^{-2\alpha/(\alpha-1)},
\end{eqnarray}
where $\tilde{V}_0=V_0[(\alpha/(\alpha-1))\tilde C/M_p]^{2\alpha/(\alpha-1)}$. In Appendix~\ref{NPLI-NC} we provide the details of the derivations of the non-canonical NPLI potential with explanation of the matching of the normalizations of our derived potential and the potential obtained in \cite{Unnikrishnan:2013vga}. We  emphasise that one can determine the non-canonical NPLI background evolutions fully analytically without any perturbative approximations or slow-roll expansions, just like in the canonical NPLI or PLI case. 
We further show in the middle panel of Fig.~\ref{NPLI-non-canonical} that the numerically obtained potentials for the non-canonical NPLI scenario matches well with an analytical from of a scalar function:
\begin{eqnarray}
V(\phi)=\frac{V_0}{(\phi/M_p)^{2\alpha/(\alpha-1)}}\left[1+\sum_{i=1}^{n}C_i\left(\frac{\phi}{\phi_e}\right)^i\right],
\label{non-cannonical-poly-pot}
\end{eqnarray}
where the polynomial modification has the same from as in the canonical case (see Eq.~(\ref{cannonical-poly-pot})). This observation indicates that NPLI demands modifying the PLI potentials that arise from different scalar field dynamics in a specific way (an added polynomial tail) to ensure graceful exit. In this case, too, one needs a polynomial at least of order 7 to obtain the correct background dynamics (see Appendix~\ref{NPLI-correction}).

%%%%%%%%%%%%%%%%%%FIGURE04%%%%%%%%%%%%%%%%%%%
%\begin{center}
%\begin{figure}[h!]
%\subfigure[\, Numerically obtained inflaton potential $V(\phi)$ for non-canonical NPLI for different values of $\alpha$ (with $q_0=70$, $\mu=0.005$, and $\beta=5$) plotted in solid lines, and compared with respective PLI potentials plotted in dotted lines. The dotted vertical lines correspond the respective graceful exit field values in NPLI.]{\includegraphics[width=7.5cm]{NPLI_NC_potential.png}}
%\subfigure[\, Comparing the numerically obtained $V(\phi)$ with an analytical function given in Eq.~(\ref{non-cannonical-poly-pot}) for $n=7$ (with $q_0=70$, $\mu=0.005$, $\beta=5$, and $\alpha=3$). The fitted coefficients are $C_{1}=-0.033$, $C_{2}=-0.451$, $C_{3}=4.776$, $C_{4}=-46.664$, $C_{5}=95.775$, $C_{6}=-75.125$, $C_{7}=20.725$ with $\phi_e=9.45\,M_p$. The lower panel shows the residual (difference from the numerically constructed potential) to the fit.]{\includegraphics[width=7.5cm]{NPLI_NC_poly_fit_degree_7.png}}
%\caption{Inflaton potential of non-canonical NPLI} 
%\label{NPLI-non-canonical-pot}
%\end{figure}
%\end{center}
%%%%%%%%%%%%%%%%%%%%%%%%%%%%%%%%%%%%%%%%%%%%%

 Non-canonical inflaton modifies the scalar power spectrum, ${\mathcal P}_{\mathcal R}^{\rm NC}={\mathcal P}_{\mathcal R}^{\rm C}/c_s$, while leaving the tensor spectrum as is. However, as $c_s$  turns out to be a constant for the choice of our non-canonical Lagrangian, the dynamics doesn't affect the forms of the scalar and tensor spectral indices. It only suppresses the tensor-to-scalar ratio with the reduced sound speed of the scalar perturbations as $r^{{\rm NPLI, NC}}=r^{{\rm NPLI}}c_s$.
%\begin{eqnarray}
%r^{{\rm NPLI, NC}}&=&r^{{\rm NPLI}}c_s\nonumber\\
%&=&\frac{16\epsilon_0}{\sqrt{2\alpha-1}}\frac{(1+\beta\epsilon_0)e^{\beta\epsilon_0N_r}+\beta(1-\epsilon_0)}{(1+\beta\epsilon_0)e^{\beta\epsilon_0N_r}-(1-\epsilon_0)}.
%\end{eqnarray}
 In the right panel of Fig.~\ref{NPLI-non-canonical}, we display the $n_s-r$ plot for the non-canonical case that shows that $r$ reduces with increasing values $\alpha$, and $\alpha>15$ makes it observationally viable \footnote{In \cite{Unnikrishnan:2013vga}, it was shown that non-canonical PLI was compatible with the then state-of-the-art data for $\alpha>4$. Here we need larger values of $\alpha$ for compatibility of non-canonical NPLI with the present data because the current data put stronger constraints on $r$ that is one order less than that was allowed at the time \cite{Unnikrishnan:2013vga} was published.}.

%%%%%%%%%%%%%%%%%FIGURE05%%%%%%%%%%%%%%%%%%%
%\begin{figure}[h!]
%\centering
%\includegraphics[width=0.45\textwidth]{NPLI_NC_r_ns.png}
%\caption{The $n_s-r$ plot for the non-canoncial NPLI scenario at $N_{\rm rem}=60$, for different $\alpha$ values compared to the canonical NPLI prediction (solid light green). For each $\alpha$ value, $\beta$ is varied continuously over $\beta\in[4,15]$ (while fixing the value of $q_0$ at 74.5); hollow circles with increasing sizes mark $\beta=4, 5, 15$, indicating the increasing values of $\beta$ along each curve. The red star marks the central $n_s$ value of $0.9728$ for PLI. The code presented in \cite{Balkenhol:2025wms} has been used to produce the $n_s-r$ contours.}
%\label{ns-r-nonc-NPLI}
%\end{figure} 
%%%%%%%%%%%%%%%%%%%%%%%%%%%%%%%%%%%%%%%%%%%%%

\section{Discussion and Summary}

 This work suggests {\it Nearly Power-law Inflation}, a framework that deviates from Power-law inflation minimally in order to end inflation ``naturally". To the best of our knowledge, this, if not the only one, is certainly the simplest way to achieve graceful exit from a power-law accelerated expansion. NPLI does have a number of attractive features that we have discussed above. We summarise them here: (i) The background evolutions of NPLI are solvable exactly analytically without any requirement of any slow-roll or perturbative expansion. PLI has the same feature that NPLI retains, even beyond its vanilla framework where one explores variant non-trivial scalar dynamics. 
(ii) The NPLI observables contains only one extra parameter ($\beta$) that is introduced by the NPLI dynamics. 
(iii) We observe that NPLI modifies the corresponding PLI inflation potentials in a very specific way (an added polynomial tail) that leads to graceful exit. 
(iv) The spectral indices (both scalar and tensor) produced by NPLI dynamics have non-zero running, that makes NPLI observationally distinguishable from PLI. However, as mostly all quasi-de Sitter evolution produces scale-dependent spectral indices, it is certainly not a smoking gun signature of NPLI.

Two questions remained unanswered in this development of NPLI that calls for further investigations. First of all, with the NPLI dynamics now in place, one needs to come up with a viable particle physics picture where such dynamics can be realised. The suggested forms of NPLI potentials (Eq.~(\ref{cannonical-poly-pot}) and Eq.~(\ref{non-cannonical-poly-pot})) that match the numerically obtained NPLI potential and give rise to the desired NPLI dynamics, can act as a guidance in constructing viable particle physics models of NPLI \footnote{A Grand Unified Theory studied in \cite{Spokoiny:1984bd} showed that it leads to a power-law scale factor with a scale dependent exponent. However, that exponent was an increasing function of time and thus yielded an exponential expansion eventually. This is contrary to what one expects in NPLI. Yet, it shows that time dependent exponent of power-law scale factor does arise in valid particle physics theories}. Secondly, in the two cases studied within NPLI here, i.e. the canonical and the non-canonical case, we noticed that the inflaton potential, though helps in graceful exit, cannot yield a post-inflationary reheating phase due to the absence of any minimum. One then needs to rely on variant reheating mechanisms that does not involve inflaton decay, such as gravitational reheating \cite{PhysRevD.35.2955, Chun:2009yu}, instant preheating \cite{Felder:1998vq, Campos:2002yk}, curvaton reheating \cite{Feng:2002nb, BuenoSanchez:2007jxm}, non-minimal \cite{Dimopoulos:2018wfg} or Ricci reheating \cite{Opferkuch:2019zbd}, etc. to complete the inflationary picture of NPLI. However, one interesting way to address the issue of reheating in NPLI would be to embed NPLI in Warm Inflation \cite{Berera:1995ie, Kamali:2023lzq, Berera:2023liv}. Warm Inflation, by construction, retains a subdominant thermal bath through dissipation during inflation that helps in a smooth transition to a radiation epoch post inflation without invoking a need for a distinct reheating phase. On the other hand, Warm Inflationary mechanism naturally suppresses the tensor-to-scalar ratio by producing scalar spectra of larger amplitudes \cite{Bartrum:2013fia, Berera:2025vsu}. Therefore, embedding NPLI in Warm Inflation looks promising, and we leave it for a future study.

%%%%%%%%%%%%%%%%%%%%%%%%%%%%%%%%%%%%%%%%%%%%%%%%%
%\acknowledgements

{\bf{ Acknowledgments:}}  SD would like to thank Swagat S. Mishra and Raghavan Rangaranjan for providing old references. SD acknowledges using ChatGPT (free version) to reverify some of the analytical results. SD and SU acknowledge IUCAA, Pune, India, for support through its Visiting Associateship Programme. DG acknowledges the Axis Bank PhD Program at Ashoka University for the PhD fellowship provided by Axis Bank.

%%%%%%%%%%%%%%%%%%%%%%%%%%%%%%%%%%%%%%%%%%%%%%%%%%%

%\end{thebibliography}

%\onecolumngrid

%\newpage 

\appendix

%\begin{center}
%{\large \bf End Matter}
%\end{center}

\section{Approximate inflaton potential in canonical NPLI}
\label{NPLI-C}

It is expected that in the $\mu x^\beta\ll1$ limit (when $\epsilon_H\rightarrow\epsilon_0$), the potential $V(x)$ as derived in Eq.~(\ref{Vx-exact}) should behave as the PLI scalar potential $V(\phi)=V_0e^{-\lambda(\phi/M_p)}$ with $\lambda=\sqrt{2/q_0}$. The exact solution for $\phi(x)$ for canonical NPLI can be given as 
\begin{widetext}
\begin{eqnarray}
\phi(x)=\phi_*+\frac{M_p}{\beta}\sqrt{\frac{2}{\epsilon_0}}\left[\ln\left(\frac{\sqrt{1+\mu x^\beta}-1}{\sqrt{1+\mu x^\beta}+1}\right)
+2\sqrt\beta\tan^{-1}\left(\frac{\sqrt{1+\mu x^\beta}}{\sqrt\beta}\right)-\ln\left(\frac{\sqrt{1+\mu }-1}{\sqrt{1+\mu }+1}\right)
-2\sqrt\beta\tan^{-1}\left(\frac{\sqrt{1+\mu}}{\sqrt\beta}\right)\right].\nonumber\\
\label{phix-exact}
\end{eqnarray}
\end{widetext}
One can expand this expression in the limit $\mu x^\beta\ll1$ to obtain (up to first order in $\mu x^\beta$) 
\begin{eqnarray}
\phi(x)\approx\tilde\phi_*+M_p\sqrt{2q_0}\left[\ln x+\frac{(\beta-1)}{2\beta(\beta+1)}\mu x^\beta\right],
\end{eqnarray}
where $\tilde\phi_*$ includes all the constants that appear in Eq.~(\ref{phix-exact}) as well as those arise from the expansion. If we keep terms up to zeroth order, then one can easily invert the expression to obtain $x(\phi)$ as 
%\begin{eqnarray}
$x(\phi)\approx e^{(\phi/M_p)/\sqrt{2q_0}}$,
%\end{eqnarray}
where we have set $\tilde\phi_*=0$. We can see from Eq.~(\ref{Vx-exact}) that $V(x)\approx V_0/x^2$ when one takes the limit $\mu x^\beta\ll1$, and in this limit we then have the form of $V(\phi)$ as 
%\begin{eqnarray}
$V(\phi)\approx V_0 e^{-\sqrt{2/q_0}(\phi/M_p)}.$ 
%\end{eqnarray}
This guarantees that one recovers the PLI inflaton potential from NPLI in the said limit. 

\section{Observables in canonical NPLI}
\label{observables}

We will define the higher order Hubble slow-roll parameters as $\epsilon_{i+1}=-d\ln\epsilon_i(N_r)/dN_r$ with $\epsilon_1=\epsilon_H$ (as in Eq.~(\ref{ansatz})). The scalar power spectrum taking the standard form ${\mathcal P}_{\mathcal R}=H_k^2/(8\pi^2M_p^2\epsilon_{1k})$ at horizon crossing $k=a_kH_k$, yields a scalar spectral index in NPLI as
\begin{eqnarray}
n_s^{\rm NPLI}&=&1-\frac{2\epsilon_0\left[(1+\beta\epsilon_0)e^{\beta\epsilon_0N_r}+\beta(1-\epsilon_0)\right]}{(1-\epsilon_0)(1+\beta\epsilon_0)(e^{\beta\epsilon_0N_r}-1)}\nonumber\\
&&-\frac{\epsilon_0\beta(\beta+1)e^{\beta\epsilon_0N_r}}{[(1+\beta\epsilon_0)e^{\beta\epsilon_0N_r}+\beta(1-\epsilon_0)](e^{\beta\epsilon_0N_r}-1)}.\nonumber\\
\label{ns}
\end{eqnarray}
Similarly, the standard form of the tensor power spectrum, ${\mathcal P}_T=2H_k^2/(\pi^2M_p^2)$, yields the tensor spectral index
\begin{eqnarray}
n_T^{\rm NPLI}=-\frac{2\epsilon_0\left[(1+\beta\epsilon_0)e^{\beta\epsilon_0N_r}+\beta(1-\epsilon_0)\right]}{(1-\epsilon_0)(1+\beta\epsilon_0)(e^{\beta\epsilon_0N_r}-1)}.
\label{nT}
\end{eqnarray}
Furthermore, the tensor-to-scalar ratio turns out to be 
\begin{eqnarray}
r^{\rm NPLI}=16\epsilon_0\frac{(1+\beta\epsilon_0)e^{\beta\epsilon_0N_r}+\beta(1-\epsilon_0)}{(1+\beta\epsilon_0)e^{\beta\epsilon_0N_r}-(1-\epsilon_0)}.
\end{eqnarray}
All these observable quantities in NPLI yield the standard PLI results, $n_s^{\rm PLI}=1-2\epsilon_0/(1-\epsilon_0)$, $n_T^{\rm PLI}=-2\epsilon_0/(1-\epsilon_0)$ and $r^{\rm PLI}=16\epsilon_0$ in the limit $N_r\rightarrow\infty$ that signifies that at very early times NPLI evolves just like PLI.

\section{Elaborating on the non-canonical NPLI scenario}
\label{NPLI-NC}

The energy density ($\rho_\phi$) and pressure ($p_\phi$) of the non-canonical inflaton field turns out to be 
\begin{eqnarray}
\rho_\phi&=&(2\alpha-1)X(X/M^4)^{\alpha-1}+V(\phi), \\
p_\phi&=&X(X/M^4)^{\alpha-1}-V(\phi), 
\end{eqnarray}
and therefore the Friedmann equations take the form
\begin{eqnarray}
3M_p^2H^2&=&(2\alpha-1)X(X/M^4)^{\alpha-1}+V(\phi), \\
-2M_p^2\dot H&=&2\alpha X(X/M^4)^{\alpha-1}.
\end{eqnarray}
One can write the inflaton potential from the Friedmann equations as 
\begin{eqnarray}
V=M_p^2H^2\left(3-\frac{2\alpha-1}{\alpha}\epsilon_H\right).
\end{eqnarray}
The form of $V(x)$ as given in Eq.~(\ref{Vx-non-c}) can then be derived in a straightforward way by inserting $H(x)$ and $\epsilon_H(x)$ from Eq.~(\ref{Hx-full}) and Eq.~(\ref{ansatz}), respectively.  The canonical kinetic term $X$ can also be extracted from the Friedmann equations:
\begin{eqnarray}
X^\alpha=(M_p^2M^{4(\alpha-1)}/\alpha) H^2\epsilon_H,
\end{eqnarray}
that yields an equation for $\phi$: 
\begin{eqnarray}
d\phi=\tilde{C}[\sqrt{1+\mu x^\beta}/(x\left(1+\frac{\mu}{\beta+1}x^\beta\right))]^{1/\alpha}dx,
\end{eqnarray}
integrating which one gets
\begin{widetext}
\begin{eqnarray}
\phi(x)=\phi_*+\frac{\alpha \tilde{C}}{\alpha-1}\left[x^{\frac{\alpha-1}{\alpha}}F_1\left(s;-\frac{1}{2\alpha},\frac1\alpha;s+1;-\mu x^\beta,-\frac{\mu x^\beta}{\beta+1}\right)-F_1\left(s;-\frac{1}{2\alpha},\frac1\alpha;s+1;-\mu,-\frac{\mu}{\beta+1}\right)\right],
\label{phix-non-c}
\end{eqnarray}
\end{widetext}
where $F_1$ is the Appell's function of the first kind, $s=(\alpha-1)/(\alpha\beta)$, and $\tilde{C}\equiv (t_*^{\alpha-1}\sqrt{2^\alpha q_0M_p^2M^{4(\alpha-1)}/\alpha})^{1/\alpha}$ is a constant of mass dimension 1.

In the $\mu x^\beta\ll1$ limit one can expect the NPLI potential to behave as the one in PLI. In this limit, the leading order $\phi(x)$ takes the form:
%\begin{eqnarray}
$\phi(x)\simeq \tilde\phi_*+\tilde Cx^p/p,$
%\end{eqnarray}
where $p=(\alpha-1)/\alpha$, and $\tilde\phi_*$ consists of all the constants in the expression of $\phi(x)$ given in Eq.~(\ref{phix-non-c}). This expression is easily invertible to obtain $x(\phi)$ as 
%\begin{eqnarray}
$x(\phi)=(p\phi/\tilde C)^{1/p},$
%\end{eqnarray}
with a choice $\tilde\phi_*=0$. In the $\mu x^\beta\ll1$ limit, $V(x)$ in Eq.~(\ref{Vx-non-c}) can also be approximated as 
$V(x)\approx V_0/x^2$,
that gives $V(\phi)$ as 
\begin{eqnarray}
V(\phi)\sim \frac{V_0(\tilde C/p)^{2/p}}{\phi^{2/p}}=\frac{\tilde V_0}{(\phi/M_p)^{2\alpha/(\alpha-1)}},
\end{eqnarray}
where $\tilde V_0=V_0(\tilde C/M_pp)^{2/p}$. This ensures that in the $\mu x^\beta\ll1$ limit the NPLI potential does behave as the PLI potential derived in \cite{Unnikrishnan:2013vga} for the non-canonical case.

\section{The suggested analytical form of NPLI inflaton potentials}
\label{NPLI-correction}

We saw that an analytical form of $V(\phi)$ cannot be obtained in NPLI due to the very fact that $\phi(x)$, both in the canonical and in the non-canonical case, cannot be analytically inverted to obtain $x(\phi)$. Though one has the exact forms of the NPLI potentials as a function of time $x$, one cannot derive the analytical forms of $V(\phi)$. However, we suggested an analytical function of $V(\phi)$, for both the canonical and non-canonical case, that fits the numerically generated $V(\phi)$ quite well. The suggested function of $V(\phi)$ has a specific form: a polynomial tail added to the respective PLI potentials (see Eq.~(\ref{cannonical-poly-pot}) and Eq.~(\ref{non-cannonical-poly-pot})). This polynomial tail is responsible for the departure from the PLI evolution in the later epochs resulting in graceful exit. 

\begin{center}
\begin{figure*}[h!]
\subfigure[\, Canonical NPLI ]{\includegraphics[width=8cm]{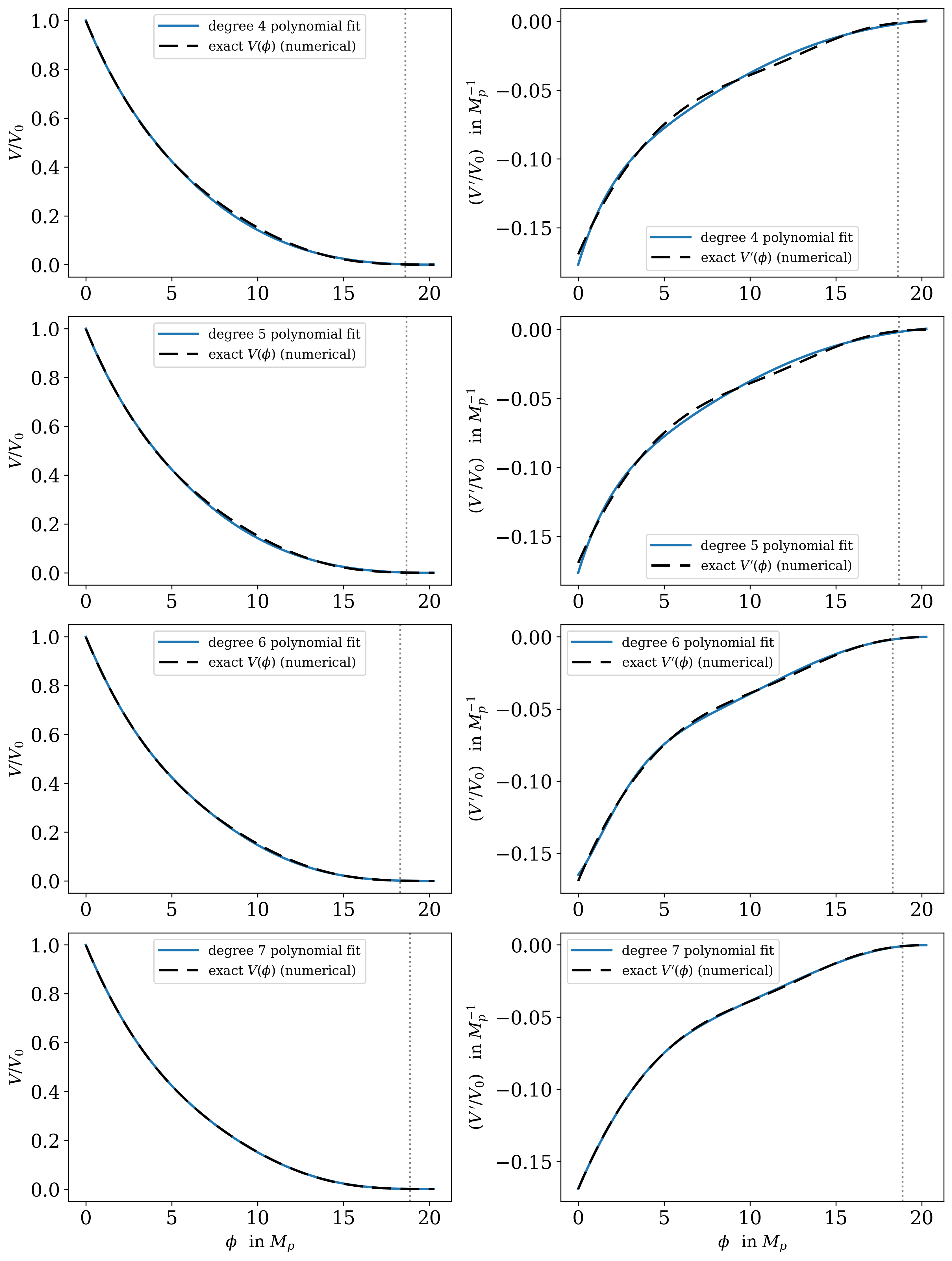}}
\subfigure[\, Non-canonical NPLI]{\includegraphics[width=8cm]{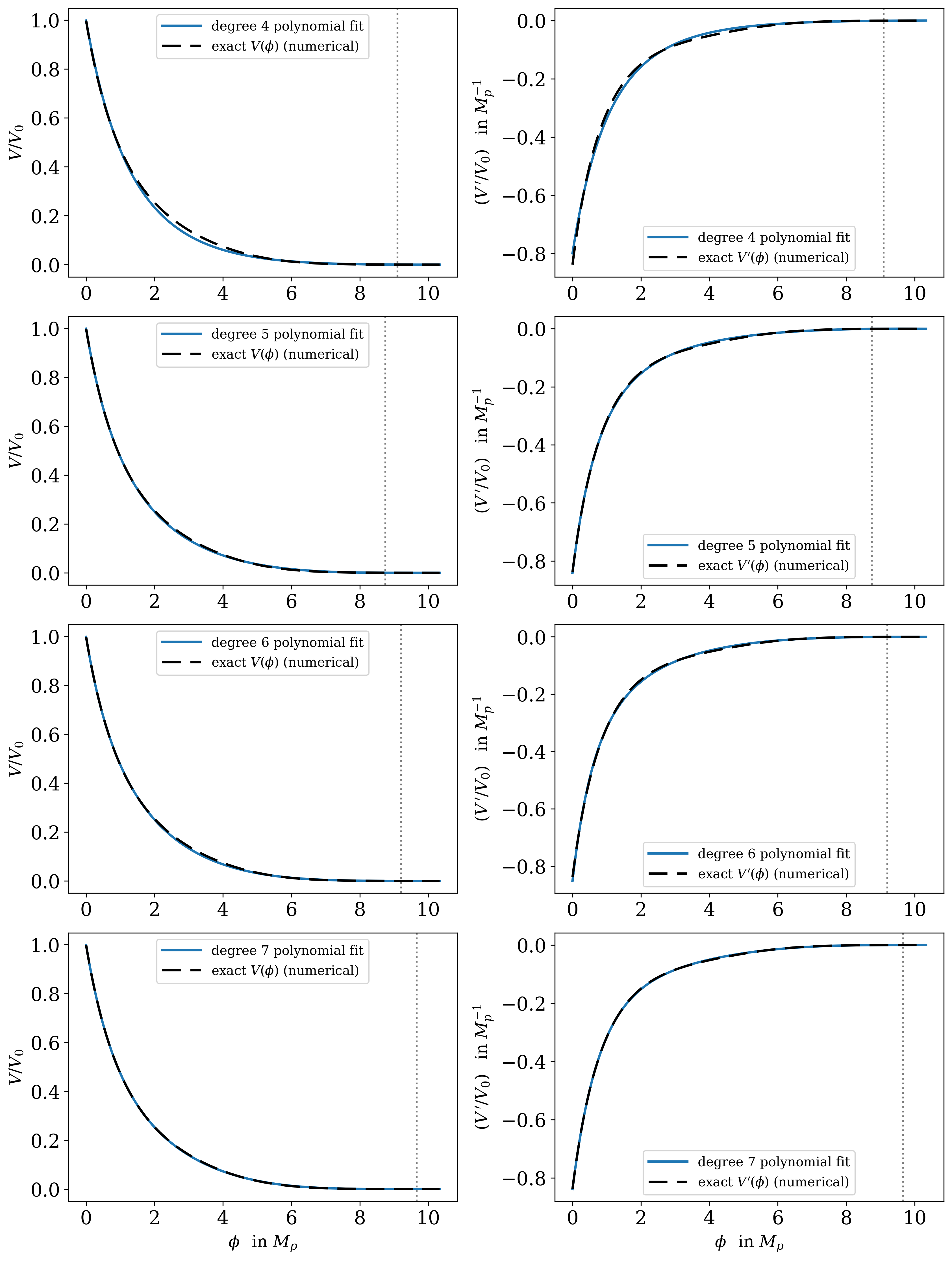}}
\caption{Comparing $V(\phi)$ and $V'(\phi)$ arising from exact background quantities of NPLI and the proposed functional form of $V(\phi)$ for $n$=4, 5, 6 and 7. We have chosen $q_0=70$, $\beta=7$, and $\mu=0.005$ for the canonical case, and $q_0=70$, $\beta=5$, $\mu=0.005$, and $\alpha=3.0$ for the non-canonical case. The dotted vertical lines mark graceful exit.} 
\label{compare-poly}
\end{figure*}
\end{center}

\begin{center}
\begin{figure*}[h!]
\subfigure[\, Canonical NPLI ]{\includegraphics[width=8cm]{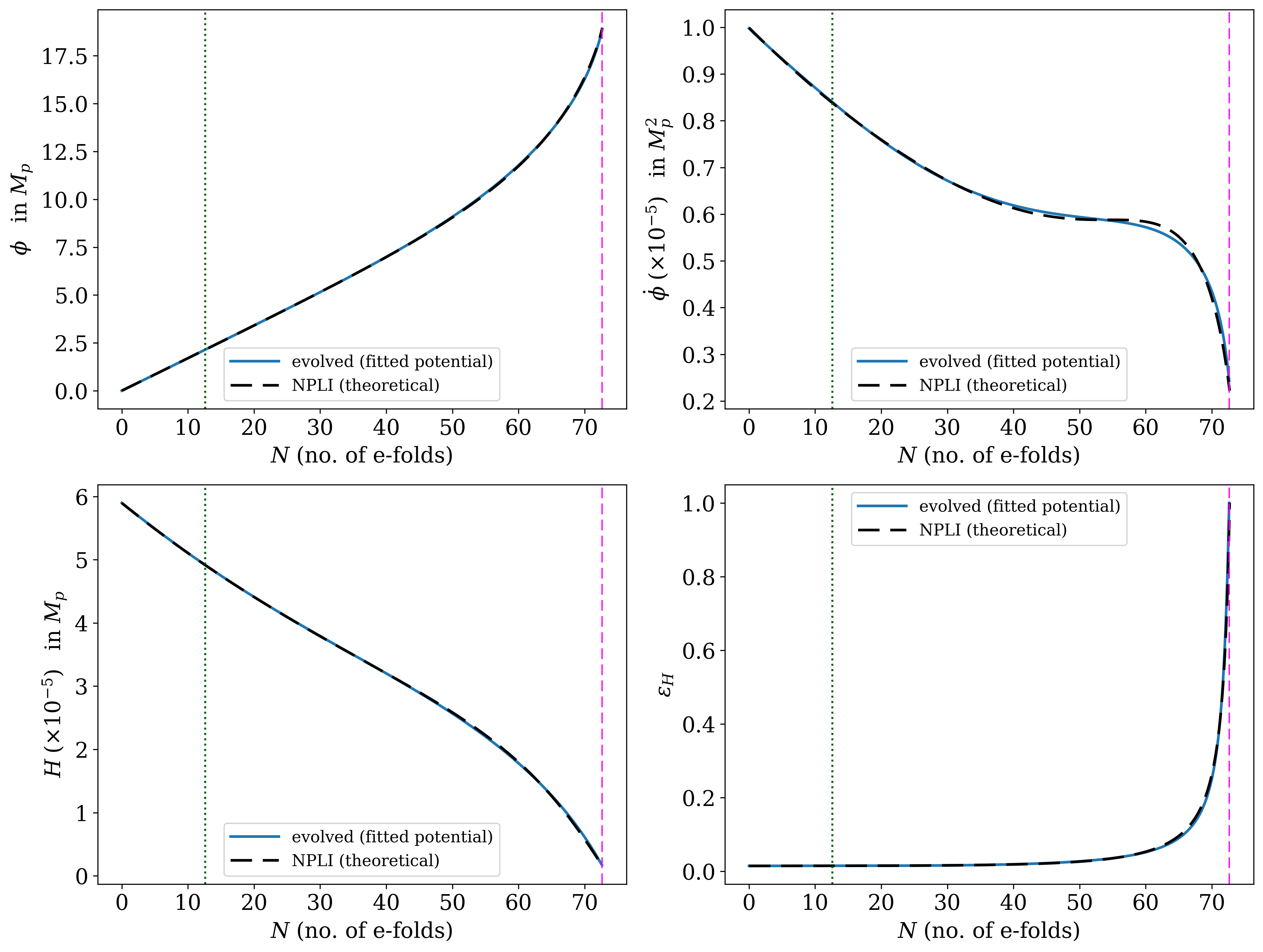}}
\subfigure[\, Non-canonical NPLI]{\includegraphics[width=8cm]{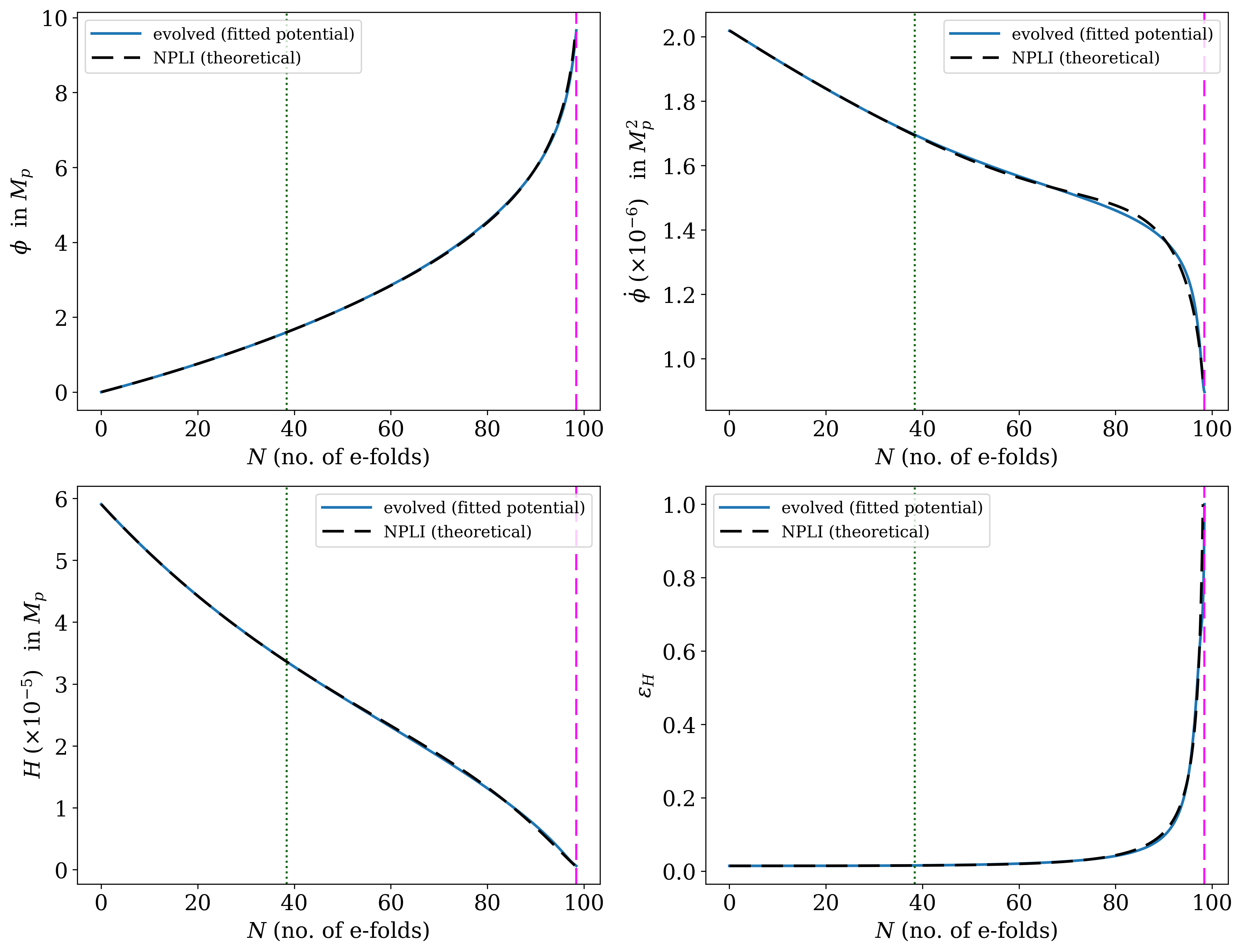}}
\caption{Comparing background quantities, $\phi(N)$, $\dot\phi(N)$, $H(N)$ and $\epsilon_H(N)$, as obtained from inflaton dynamics along the proposed functional form of $V(\phi)$ with $n=7$ with that of the ones arising from the exact background quantities derived in NPLI. The dotted vertical magenta lines mark the graceful exit, while the green dotted vertical lines mark $N_r=60$. We have chosen $q_0=70$, $\beta=7$, and $\mu=0.005$ for the canonical case, and $q_0=70$, $\beta=5$, $\mu=0.005$, and $\alpha=3.0$ for the non-canonical case.} 
\label{compare-bg}
\end{figure*}
\end{center}

We found that the polynomial tail should at least be of order 7, in both the canonical and non-canonical case, so that the proposed functional form of $V(\phi)$ yields the same background dynamics as the exact background quantities derived in NPLI. As the inflaton's equation of motion (EoM) involves $V'(\phi)$, the fitted polynomial function should not only match well with the $V(\phi)$ that one obtains numerically in NPLI, but also with $V'(\phi)$ in order to yield the correct background evolution as per NPLI. This happens when we take the polynomial at least of order 7, as we show in Fig.~\ref{compare-poly} for both the canonical and the non-canonical case. We then evolve the inflaton's EoM numerically with the proposed functional form of $V(\phi)$ with $n=7$, for both canonical and non-canonical inflaton, and show in Fig.~\ref{compare-bg} that such a potential yields the evolution of the background quantities as predicted by NPLI. The evolution of the background quantities have been plotted in terms of number of $e$-folds $N$ (and not $N_r$ which is the remaining number of inflation before graceful exit as defined in Eq.~(\ref{Nr-exact})) that has a form 
\begin{eqnarray}
N(x)=\frac{1}{\epsilon_0}\ln x-\frac{1}{\beta\epsilon_0}\ln\left(\frac{1+\frac{\mu}{\beta+1}x^\beta}{1+\frac{\mu}{\beta+1}}\right).
\label{Nx}
\end{eqnarray}
This equation is easily invertible to obtain $x(N)$ that helps one write the background quantities plotted in Fig.~\ref{compare-bg} as functions of $N$.

%%%%%%%%%%%%%%%%%FIGURE06%%%%%%%%%%%%%%%%%%%
%%%%%%%%%%%%%%%%%%%%%%%%%%%%%%%%%%%%%%%%%%%%%

%%%%%%%%%%%%%%%%%FIGURE07%%%%%%%%%%%%%%%%%%%
%%%%%%%%%%%%%%%%%%%%%%%%%%%%%%%%%%%%%%%%%%%%%

%%%%%%%%%%%%%%%%%%%%%%%%%%%%%%%%%%%%%%%%%%%%%%%%%%%
%\begin{thebibliography}{99}
\label{Bibliography}

\end{document}